\documentclass[aps,prapplied,twocolumn,superscriptaddress,floatfix,nofootinbib,nobalancelastpage,raggedbottom]{revtex4-2}
\usepackage{graphicx}
\usepackage{amsmath,amssymb,bm}
\usepackage{xcolor}
\usepackage{hyperref}

\begin{document}

\title{Atom-Based Bias-Field Stabilization for RF Optically Pumped Magnetometers}

\author{Sofia Kampouridou}
\email[Contact author: ]{skampour@gmu.edu}
\affiliation{Department of Physics \& Astronomy, George Mason University, Fairfax, Virginia 22030, USA}
\author{Karen L. Sauer}
\email[Contact author: ]{ksauer1@gmu.edu}
\affiliation{Department of Physics \& Astronomy, George Mason University, Fairfax, Virginia 22030, USA}
\affiliation{Quantum Science and Engineering Center, George Mason University, Fairfax, Virginia 22030, USA}
\author{Özgül Karataş}
\affiliation{Department of Electricity \& Energy, Konya Technical University, 42250, Konya, Türkiye}
\author{Thomas Kornack}
\affiliation{Twinleaf LLC, 300 Deer Creek Drive Suite 300, Plainsboro, NJ 08536, USA}
\author{Casey Oware}
\affiliation{Twinleaf LLC, 300 Deer Creek Drive Suite 300, Plainsboro, NJ 08536, USA}

\begin{abstract}
Radio-frequency (RF) optically pumped magnetometers (OPMs) rely on narrow magnetic-resonance linewidths to detect oscillating magnetic fields with femtotesla-level sensitivity. However, the same narrow linewidth also makes them highly susceptible to fluctuations of the bias magnetic field, which shift the Larmor frequency away from the target RF frequency and reduce, or even eliminate, the resonant response. For example, a longitudinal 60-Hz field of only 1 $\mu$T, as can be encountered in laboratory environments due to mains currents, is sufficient to drive the magnetometer far off resonance and effectively eliminate its response to the target RF field, rendering the sensor inoperable without stabilization. Yet many potential applications require OPMs to operate outside magnetic shields. Here, we demonstrate a three-axis feedback method that stabilizes both the magnitude and direction of the bias field using the same ensemble of $^{87}\mathrm{Rb}$ atoms for stabilization and RF detection. Three independent error signals derived from the atomic response enable simultaneous compensation of longitudinal and transverse disturbances without degrading the resonant sensitivity. We also develop a model that predicts the magnetometer response to multidimensional disturbances and identifies the disturbance frequency and amplitude limits for a given resonance linewidth. These results establish an atom-based approach to three-dimensional bias-field stabilization in finite-field RF OPMs.
\end{abstract}

\maketitle

\section{Introduction}

Optically pumped magnetometers (OPMs) provide sensitive, non-cryogenic magnetic-field detection. They have been developed for applications ranging from biomagnetism to low-field nuclear magnetic resonance (NMR) and nuclear quadrupole resonance (NQR) \cite{kominis2003subfemtotesla,bio_room_temp,SAVUKOV_NMR,Lee2006NQR}. Radio-frequency (RF) OPMs are particularly attractive for detecting oscillating magnetic fields, offering femtotesla-level sensitivity over a broad frequency range \cite{Chalupczak2012,Savukov2014RF,Keder2014}.

The narrow resonance linewidth that gives RF OPMs their high sensitivity also makes them extremely vulnerable to fluctuations of the bias magnetic field. Because RF detection relies on matching the Larmor frequency to the signal frequency, changes in the bias field shift the magnetometer off resonance and reduce its response. For the sensor used in this work, a FWHM linewidth of approximately 0.5 kHz corresponds to only 70 nT, whereas environmental magnetic-field disturbances can easily reach several orders of magnitude larger. Consequently, an uncompensated RF OPM can be shifted hundreds of linewidths from resonance, effectively rendering the sensor blind to the target RF signal. For this reason, many high-sensitivity RF OPMs have been operated inside $\mu$-metal and RF shields \cite{Savukov2014RF,Lee2006NQR,Chalupczak2012}. Shielding adds cost and bulk, restricts sensor motion, and is impractical for many field applications, such as NQR detection of explosives or sensing of sources more than a few centimeters away \cite{unshielded_cosensor}.

Maintaining the Larmor frequency alone is not sufficient in finite-field RF magnetometers. Longitudinal disturbances detune the resonance, while transverse disturbances alter optical pumping, RF excitation efficiency, and readout geometry \cite{Bloom:62}. The magnetometer may therefore remain on resonance while the detected signal is substantially reduced by transverse magnetic-field components. This effect becomes especially significant at low operating frequencies, where the bias field is small, and in applications involving sensor motion through the Earth's field.

Several approaches have been developed to mitigate magnetic disturbance without shielding. Gradiometric detection with multiple sensors relies on spatial variations in the target RF field and is therefore best suited to nearby RF sources; the rapid spatial decay of magnetic-field gradients limits its effectiveness for detecting distant sources \cite{unshielded_cosensor,fluxgate_cosensor}. Other approaches compensate the field directly. In-situ triaxial compensation from the magnetometer's own response has been developed for spin-exchange-relaxation-free (SERF) OPMs \cite{Fang2012,Niu2023,SERF-two_stage_shield}, but those sensors operate near zero field, where each component is nulled about zero rather than stabilized about a finite bias field, as required for an RF magnetometer.

Active compensation measures environmental disturbances and generates compensating fields close to the magnetometer. In RF OPMs, this has commonly been implemented using fluxgate magnetometers \cite{unshielded_cosensor,fluxgate_cosensor}, while secondary OPMs have also been employed to measure bias-field disturbances for active compensation \cite{fluxgates}. These approaches require additional sensors and do not measure the field directly at the atoms. Fluxgates are placed at a distance from the vapor cell to avoid perturbing the measurement \cite{fluxgate_cosensor}, and a field gradient between the stabilization sensor and the sensing volume limits the cancellation \cite{fluxgates}.

A more compact alternative is to use the sensing atoms themselves as the field reference, for example by locking the phase of the OPM's own resonant response to zero \cite{Renzoni}. This approach stabilizes the longitudinal component of the bias field, while the transverse fields are manually adjusted. Three-dimensional atom-based stabilization has also been demonstrated using a natural-abundance Rb cell, in which one isotope serves as a variometer while the second isotope performs the RF sensing \cite{Dhombridge2022}. This approach requires simultaneous operation of two isotope-specific resonances and their associated stabilization and measurement channels, and reduces the number of atoms for resonant measurement.

Here we demonstrate an atom-based method for continuously measuring and compensating three-dimensional deviations of the bias field using the same ensemble of $^{87}\mathrm{Rb}$ atoms that performs the RF sensing. Information about the three field components is encoded in the magnetometer signal through intentional bias field modulation and is extracted in distinct frequency bands, so that the three loops operate simultaneously without degrading the sensor's inherent sensitivity of 6.3 $\mathrm{fT_{rms}/\sqrt{Hz}}$ at $f_0=200$ kHz.

In a controlled shielded environment, we characterize the magnetometer's response to separate and simultaneous perturbations along different axes. For longitudinal disturbances, we demonstrate suppression factors of more than 3 orders of magnitude for slow Earth-scale fields and more than two orders of magnitude for 60 Hz fields substantially larger than ambient mains interference. The transverse feedback loops also effectively suppress disturbances along their respective axes. We develop a model combining the steady-state Bloch response with the closed-loop PID response, which reproduces the observed behavior under a wide range of multi-dimensional disturbances and reveals a simple scaling between perturbation amplitude, perturbation frequency, atomic coherence time, and feedback strength.

\section{Theory}
\label{ch:theory}
\subsection{Magnetometer Signal Model}

The target bias field is oriented along the pump direction, $\mathbf{B}_0 = B_0 \hat{z}$, where $B_0=\frac{\omega_0}{\gamma}$ sets the target Larmor frequency $\omega_0$, and a weak RF magnetic field $\mathbf B_{\mathrm{1}} = B_1\cos(\omega_0 t+\varphi_0)\,\hat q$ is applied at the target frequency to drive the magnetic resonance. The complex amplitude of the steady-state transverse spin polarization, up to a phase factor determined by the RF excitation phase and direction, is given by the Bloch-equation solution,

\begin{equation}
P_{\perp}^{ss} = \frac{1} {2} \frac{\gamma B_1 T_2} {1+i\gamma\delta B T_2},
\label{eq:Bloch}
\end{equation}
where $\gamma$ is the gyromagnetic ratio, $T_2$ is the transverse spin-coherence time, and $\delta B = B_0-|\mathbf B|$ is the deviation of the magnetic-field magnitude from its target value. The real and imaginary parts of the complex response describe the in-phase and out-of-phase components of the atomic polarization relative to the on-resonance response \cite{Corney,Bloch,Happer1987}. The complex demodulated optical-rotation signal is proportional to the transverse polarization,

\begin{equation}
 S = \alpha P_{\perp}^{\,ss} g(\hat n),
\label{eq:Signal}
\end{equation}
where $\alpha = V_{\mathrm{tot}}  \ell  r_e c f_{osc} n D(\nu)$ contains the optical and detection constants of the magnetometer. Here $V_{\mathrm{tot}}$ is the sum of the balanced-polarimeter photodiode voltages, $\ell$ is the effective probe path length through the vapor, $r_e$ is the classical electron radius, $c$ is the speed of light, $f_{osc}$ is the oscillator strength of the optical transition, $n$ is the alkali density, and $D(\nu)$ is the optical dispersion function \cite{Savukov2005}.

The factor $g(\hat n)$, where $\hat{n}=\frac{\mathbf B}{|\mathbf B|}$, accounts for changes in coherent polarization, RF excitation efficiency, and optical readout as the bias-field direction deviates from the pump direction.
A simple geometric model predicts

\begin{align}
g(\hat{n}) = (\hat{n} \cdot \hat{z}) \sqrt{1 - (\hat{n} \cdot \hat{q})^2}
\sqrt{1 - (\hat{n} \cdot \hat{p})^2},
\label{g(n)}
\end{align}
where $\hat{z}$ denotes the pump direction, $\hat{q}$ the direction of the RF excitation field, and $\hat{p}$ the direction of the probe beam. For the experimental geometry considered here, the pump beam defines the $z$-axis, the probe beam defines the $x$-axis, and $\hat y = \hat z \times \hat x$ completes the right-handed coordinate system. In our experiment, the RF excitation field is applied along the probe direction, such that $\hat q = \hat p = \hat x$. Writing $\hat n=\sin\theta\cos\phi\,\hat x+\sin\theta\sin\phi\,\hat y+\cos\theta\,\hat z$ in spherical coordinates, with polar angle $\theta$ and azimuthal angle $\phi$, Eq.~\eqref{g(n)} becomes
\begin{equation}
  g(\theta,\phi) = \cos\theta\left(1-\sin^2\theta\cos^2\phi\right).
  \label{g_reduced}
\end{equation}
Field misalignment along the probe direction ($\phi=0$) gives $g=\cos^3\theta$, while misalignment along the $y$-direction ($\phi=\pi/2$) gives $g=\cos\theta$.

\begin{figure}
    \centering
    \includegraphics[width=0.9\linewidth]{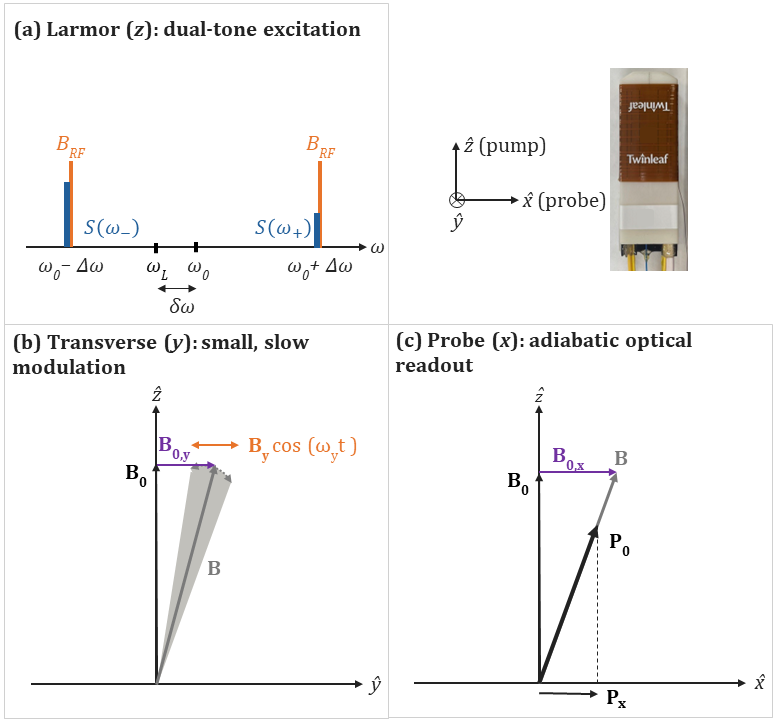}
    \caption{Error-signal generation for the (a) Larmor, (b) $y$-axis, and (c) $x$-axis feedback loops. (a) Orange: applied tones of equal amplitude $B_{\mathrm{RF}}$; blue: magnitude of the atomic response at each tone, larger for the tone closer to the Larmor frequency $\omega_L$. (b) Gray: bias field tilted by the ambient transverse component $B_{0,y}$ (purple); shaded: range of field directions during the modulation $B_y\cos(\omega_y t)$ (orange). (c) Gray: bias field tilted by $B_{0,x}$ (purple); black: spin polarization of magnitude $P_0$ following the field adiabatically; dashed: its projection $P_x$ onto the probe axis. Lengths not to scale. Top right: sensor with geometry.}
    \label{fig:error_signals}
\end{figure}

Equation \eqref{eq:Signal} shows that the signal amplitude can be reduced through two distinct mechanisms: detuning of the Larmor frequency from its target value ($\delta B\neq0$) and misalignment of the bias-field direction with respect to the pump, probe, and excitation axes ($g(\hat n)<1$). These mechanisms motivate the implementation of the longitudinal and transverse feedback loops, respectively. Figure~\ref{fig:error_signals} illustrates how each loop derives its error signal from the atomic response, and the following subsections develop the theory behind each mechanism.

\subsection{Longitudinal ($z$)-Axis/Larmor Error Signal}
Larmor feedback minimizes $\delta B$ by matching the Larmor frequency to its target value. Let $\omega_L = \gamma |\mathbf B|$ denote the Larmor frequency, and $\omega_0 = \gamma B_0$ the target frequency. The corresponding frequency detuning is $\delta\omega = \omega_0-\omega_L = \gamma\delta B$. Because perturbations parallel to $\mathbf{B}_0$ produce changes in the Larmor frequency that add directly to the target field, the Larmor feedback operates along the $z$-axis. For purely longitudinal perturbations, $g(\hat{n}) = 1$ and the magnetometer response is determined entirely by the frequency detuning $\delta \omega$.

To measure $\delta\omega$, two off-resonant excitation tones of amplitude $B_{\mathrm{RF}}$ are applied symmetrically about the target frequency at $\omega_\pm=\omega_0\pm\Delta\omega$ [Fig.~\ref{fig:error_signals}(a)], where $\Delta\omega\gg\delta\omega$ over the desired operating range. The detuning of each excitation tone from the actual Larmor frequency is $\omega_\pm-\omega_L = \delta\omega\pm\Delta\omega$. Using Eqs.~\eqref{eq:Bloch} and~\eqref{eq:Signal}, the corresponding magnitude response is

\begin{equation}
\left| S(\omega_{\pm}) \right| = \frac{1}{2}\frac{\alpha \gamma B_{\mathrm{RF}} T_2} {\sqrt{1+(\delta \omega \pm \Delta\omega)^2 T_2^2}} .
\end{equation}

In the far-off-resonance limit, $\Delta\omega T_2 \gg1$, this reduces to

\begin{equation}
\left| S (\omega_{\pm}) \right| \approx \frac{1}{2}\frac{\alpha \gamma B_{\mathrm{RF}}} {{|\delta \omega \pm \Delta\omega}|}.
\end{equation}

The difference between the responses at the two excitation frequencies is therefore

\begin{equation}
\begin{aligned}
\left| S(\omega_{-}) \right| - \left| S(\omega_{+}) \right|
&= \frac{1}{2}\alpha\gamma B_{\mathrm{RF}}
\left(
\frac{1}{|\delta\omega-\Delta\omega|}
-\frac{1}{|\delta\omega+\Delta\omega|}
\right) \\
&\approx \frac{\alpha\gamma B_{\mathrm{RF}}}{\Delta\omega^2}
\delta\omega,
\end{aligned}
\end{equation}
\noindent 
where the final approximation follows from $\delta\omega\ll\Delta\omega$. The amplitude difference is therefore proportional to the frequency detuning and serves as the Larmor-feedback signal,
\noindent 
\begin{equation}
\epsilon_z= \frac{\alpha \gamma B_{\mathrm{RF}}}{\Delta\omega^2} \delta\omega.
\label{z_error}
\end{equation}

Although not used by the feedback loop, the detuning can also be obtained directly from the phase of the resonant signal. From Eq.~\eqref{eq:Bloch}, the normalized resonant response may be written as
\noindent 
\begin{equation}
 S_{\mathrm{norm}} = \frac{1}{1+i\,\delta\omega\,T_2} = \frac{1-i\,\delta\omega\,T_2}{1+\delta\omega^2 T_2^2}.
\label{eq:detuning_phase}
\end{equation}

The ratio of the out-of-phase to the in-phase component is therefore $\tan\psi=\operatorname{Im}( S_{\mathrm{norm}})/\operatorname{Re}( S_{\mathrm{norm}})=-\delta\omega T_2$, so that the signal phase $\psi$ provides a direct measure of the detuning.

While the Larmor-feedback loop minimizes the frequency detuning $\delta\omega$, the transverse-feedback loops act to maximize $g(\hat n)$ by suppressing magnetic-field components perpendicular to $\mathbf B_0$. The $y$- and $x$-axis feedback loops therefore provide measurements of transverse field perturbations and restore alignment of the total magnetic field with the pump axis.

\subsection{Transverse ($y$)-Axis Error Signal}
\label{sec:y_error}
A small and slow modulation field applied along the $y$ direction produces a first-harmonic response in the Larmor-feedback signal that is proportional to the ambient transverse field component $B_{0,y}$, allowing transverse perturbations to be measured and corrected. The modulation field is $\mathbf B_y(t)=B_y\cos(\omega_{y}t) \hat{y}$, giving a total magnetic field $\mathbf B(t)=B_0\hat z +[B_y\cos(\omega_y t)+B_{0,y}]\, \hat y$ [Fig.~\ref{fig:error_signals}(b)]. The Larmor frequency is then

\begin{equation}
\omega_L(t) = \gamma B_0 \sqrt{ 1+ \frac{ \left[ B_y\cos(\omega_y t) + B_{0,y} \right]^2 } {B_0^2} },
\end{equation}
and the corresponding frequency detuning $\delta\omega(t) = \omega_0-\omega_L(t)$. Since the transverse field is much smaller than the bias field, $ B_y\cos(\omega_y t) + B_{0,y} \ll B_0$, expanding to lowest non-vanishing order gives

\begin{equation}
\begin{aligned}
\delta\omega(t)
&\approx -\frac{\gamma}{2B_0}
\left[B_y\cos(\omega_y t)+B_{0,y}\right]^2 \\
&= -\frac{\gamma}{2B_0}
\big[
B_y^2\cos^2(\omega_y t) \\
&\qquad + 2B_yB_{0,y}\cos(\omega_y t)
+ B_{0,y}^2
\big].
\end{aligned}
\label{y-modulation}
\end{equation}

The terms proportional to $B_y^2$ and $B_{0,y}^2$ do not contribute to the desired first-harmonic response. Using
\begin{equation}
B_y^2\cos^2(\omega_y t) = \frac{B_y^2}{2} \left[ 1+\cos(2\omega_y t) \right],
\end{equation}
the $B_y^2$ term contributes a static frequency offset and a second-harmonic response at $2\omega_y$, while the $B_{0,y}^2$ term contributes only a static offset. The static contributions are suppressed by the longitudinal feedback loop, whereas the second-harmonic response can be excluded from the resonant response by choosing $\omega_y$ such that the response lies outside the atomic bandwidth.

The only remaining first-harmonic contribution arises from the cross term in Eq.~\eqref{y-modulation} and is proportional to the unwanted transverse field $B_{0,y}$. Through Eq.~\eqref{z_error}, this modulation is mapped directly onto the Larmor-feedback signal. Demodulation at $\omega_y$ with a reference phase of $\pi$ therefore yields a positive transverse-feedback signal proportional to $B_{0,y}(t)$,

\begin{equation}
\epsilon_y(t) = \frac{\alpha\gamma B_{\mathrm{RF}}} {\Delta\omega^2} \frac{\gamma B_y}{B_0} B_{0,y}.
\label{y_error}
\end{equation}

\subsection{Probe ($x$)-Axis Error Signal}
\label{sec:x_error}
The probe-axis feedback exploits the crossed pump-probe geometry of the magnetometer in the adiabatic regime, where the characteristic perturbation frequency satisfies $\omega \ll \omega_0$. In this limit, a transverse magnetic-field component along the probe direction, $B_{0,x}$, produces a quasi-static tilt of the atomic polarization [Fig.~\ref{fig:error_signals}(c)]. Following Ref.~\cite{Savukov_adiabatic}, the resulting transverse polarization component is

\begin{equation}
P_x = P_0\frac{B_{0,x}}{B_0},
\label{Px_adiabatic}
\end{equation}
where $P_0$ is the steady-state spin polarization in the absence of transverse perturbations. The balanced polarimeter measures this transverse polarization through Faraday rotation, producing a DC output proportional to $P_x$ and thus to the transverse field component. This signal serves as the error signal for probe-axis feedback,

\begin{equation}
\epsilon_x = \frac{\alpha P_0}{B_0}B_{0,x}.
\label{x_error}
\end{equation}

\subsection{Feedback}

The feedback signals derived in Eqs.~\eqref{z_error}, \eqref{y_error}, and \eqref{x_error} provide direct measures of the total and transverse magnetic-field perturbations. These signals are processed by PID controllers, which generate compensating magnetic fields to suppress perturbations and restore the target bias field. For a sinusoidal magnetic perturbation of amplitude $B_i$ applied along any axis $i\in \{x,y,z\}$ and angular frequency $\omega$, the residual field deviation under closed-loop operation can be written as

\begin{equation}
\label{dB}
\delta B_i(t) = \Re\left\{ \frac{B_i e^{i \omega t}}{\tilde{G}(\omega)} \right\},
\end{equation}
where $\tilde G(\omega)$ is the closed-loop response function,
\begin{equation}
\label{gain}
\tilde{G}(\omega) = 1 + P + \frac{PI}{i\omega} + i\omega PD,
\end{equation}
and $P, I, D$ the proportional, integral and derivative gains, respectively. For low-frequency perturbations that dominate environmental magnetic noise, the integral term dominates both the proportional and derivative contributions, such that ${I}/{\omega}\gg 1$, ${I}/{\omega}\gg\omega D$. In this regime,

\begin{equation}
|\tilde G(\omega)| \approx \frac{PI}{\omega},
\end{equation}
and the magnitude of the residual field scales as

\begin{equation}
\left | \delta B_i \right |\sim \frac{B_i\omega}{PI} .
\label{generic_scaling}
\end{equation}

Thus the residual field is $\sim90^\circ$ out of phase with the perturbation. Equation~\eqref{generic_scaling} applies to perturbations along any axis. The consequences, however, differ for longitudinal and transverse perturbations. For longitudinal perturbations of amplitude $B_z$, the residual field directly modifies the Larmor frequency. Combining Eqs.~\eqref{dB}, \eqref{gain}, and \eqref{eq:Bloch}, the magnetometer signal remains near its maximum value provided that

\begin{equation}
B_z\,\omega \lesssim \frac{PI}{\gamma T_2}.
\label{longitudinal_feedback}
\end{equation}

For fixed controller parameters and atomic linewidth, the product $B_z\,\omega$ therefore serves as a convenient figure of merit, highlighting the tradeoff between perturbation amplitude and rate of variation.

For transverse perturbations, the dominant effect is instead a change in the field orientation. Defining the transverse field magnitude $B_\perp = \sqrt{B_{0,x}^2+B_{0,y}^2}$, and using Eq.~\eqref{generic_scaling}, the angular deviation associated with a transverse perturbation remains small provided that

\begin{equation}
\frac{B_\perp}{B_0}\,\omega \ll PI.
\label{transverse_feedback}
\end{equation}
Under this condition, residual transverse field components remain small compared to the target bias field. With the Larmor loop controlling the total field magnitude, their remaining effect is reduction of signal amplitude through field misalignment. Longitudinal and transverse perturbations may therefore be treated approximately independently, and Eqs.~\eqref{eq:Bloch}, \eqref{g_reduced} and \eqref{dB} provide a simple model for simultaneous three-dimensional perturbations.

\section{Experimental Setup}

\subsection{Sensor}

The sensing element is a $1 \times 1 \times 0.35~\mathrm{cm^3}$ vapor cell containing isotopically enriched $^{87}\mathrm{Rb}$, 50 Torr of $\mathrm{N_2}$ quenching gas and 600 Torr of Ne buffer gas. The cell is optically heated to $140^\circ$C to create an atomic vapor. A circularly polarized pump beam tuned to the atomic $\mathrm{D_1}$ line propagates along the $z$-axis, parallel to the static bias field $B_0$, and optically pumps the atomic ensemble. A linearly polarized probe beam, approximately 200 GHz red-detuned from the $\mathrm{D_1}$ transition, propagates along the orthogonal $x$-axis and traverses the cell 35 times to amplify the optical-rotation signal. The transmitted probe is analyzed with a balanced polarimeter, providing a measurement of the transverse atomic polarization through Faraday rotation \cite{happer1967}. The pump, probe, heater and polarimeter are fiber-coupled. A description of the sensor can be found in Refs.~\cite{JonesVector,QUIROZ2022}.

The magnetometer operates near a target Larmor frequency of $f_0 = 200$ kHz, corresponding to a bias field of approximately $B_0 = 29~\mu$T. This operating point was selected primarily for experimental convenience while still operating in a regime in which the RF OPM promises to out-perform conventional coil detection \cite{SAVUKOV_NMR}. Pump and probe operating conditions are optimized to maximize signal-to-noise ratio, with powers at the milliwatt level. Under nominal operating conditions, the atomic linewidth is approximately 0.5 kHz.

A set of orthogonal field coils generates the static bias field along the pump direction ($z$). The coils have a diameter of 4 cm and a length of 10 cm. An additional transverse coil is used for the $y$-feedback architecture described in the following section. The sensor is mounted at the center of the coil assembly and enclosed within RF and $\mu$-metal shields to suppress environmental noise and magnetic-field fluctuations. Under these operating conditions, the magnetometer exhibits a resonant magnetic-field sensitivity of 6.3 $\mathrm{fT_{rms}/\sqrt{Hz}}$. The associated optical-rotation signal is used both as the primary sensor output and as the source of the feedback error signals described in the following section.

\subsection{Feedback Architecture}

\begin{figure}
    \centering
    \includegraphics[width=1.05\linewidth]{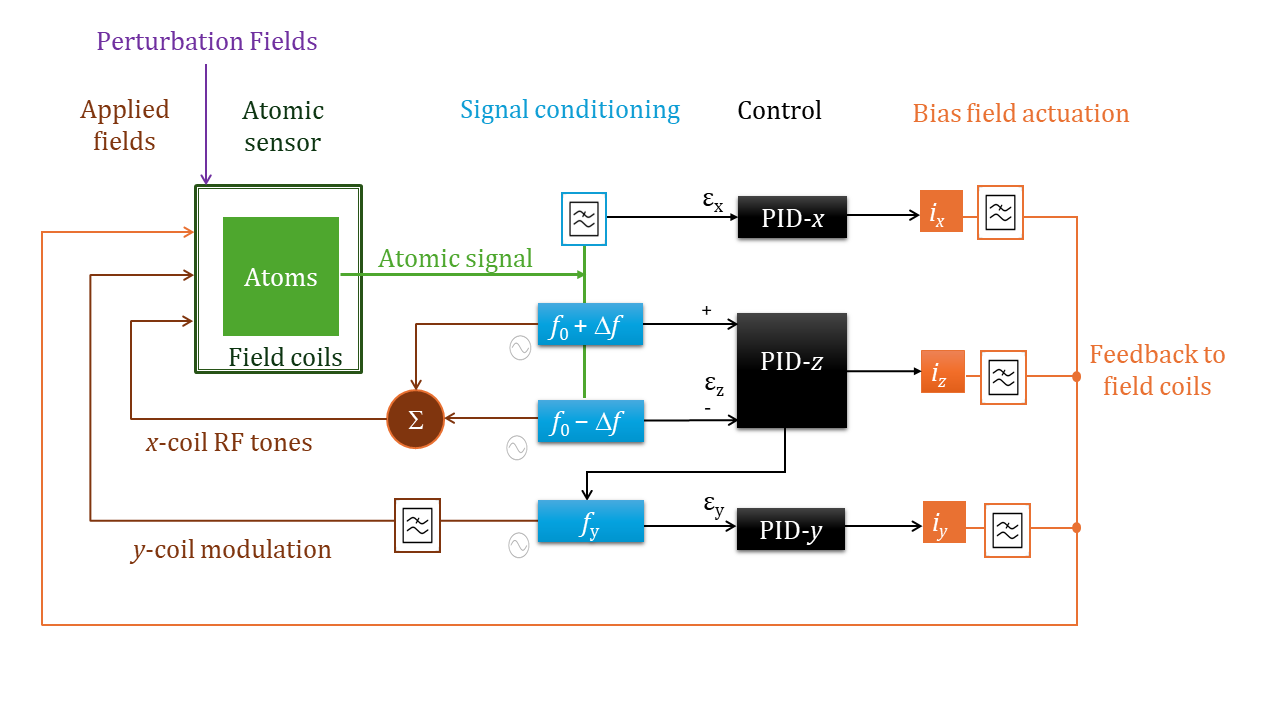}
    \caption{Schematic of the electronic feedback architecture. Three independent error signals are extracted from the atomic response and supplied to dedicated PID controllers continuously driving the $x$-, $y$-, and $z$-axis field coils. Longitudinal deviations are detected using dual sideband excitation at $f_0 \pm \Delta f$, $y$-axis deviations are encoded through a slow tipping modulation at $f_y$, and $x$-axis deviations are measured directly from the DC polarimeter output.}
    \label{setup}
\end{figure}

The electronic architecture uses the atomic response itself to continuously measure three-dimensional deviations of the bias field and generate the corresponding corrective fields. Independent frequency components of the atomic signal are conditioned, demodulated, and routed into dedicated feedback loops acting along each axis, as described in Section~\ref{ch:theory}. Figure~\ref{setup} illustrates the overall feedback concept and signal flow. The three feedback loops operate in orthogonal spatial directions and are extracted from distinct frequency components of the atomic signal. Table~\ref{tab:feedback} summarizes the operating frequencies, signal-conditioning parameters, and filtering bandwidths associated with each feedback loop. Note that while Larmor and $y$-feedback loops were chosen for feedback stability, the bandwidth of the $x$-feedback loop was simply chosen to be comparable to that of the other transverse loop.

The balanced polarimeter output is processed through three parallel detection channels. The primary channel consists of a lock-in amplifier referenced to the resonant excitation frequency $f_0$. As shown in Fig.~\ref{setup}, a third-order RC filter with $\tau = 0.3$ ms provides an effective sensor bandwidth of approximately 270 Hz, comparable to the HWHM atomic linewidth.

Longitudinal field stabilization is implemented using two additional lock-in amplifiers referenced at $f_0 \pm \Delta f$, where $\Delta f = 20$ kHz. This offset was chosen to be much greater than the atomic linewidth while spanning around 10\% of the target frequency, which makes the feedback easier to initialize. Equation~\eqref{z_error} shows that the error signal scales as $B_{\mathrm{RF}}/\Delta\omega^2$, so there is a trade-off between tone amplitude and their offset. Smaller offsets are attractive when scaling to lower operating frequencies. Adjusting $B_{\mathrm{RF}}$ and $\Delta f$ accordingly suggests a route to active longitudinal stabilization at lower operating fields. The resulting lock-in outputs provide the measure and setpoint inputs to the $z$-PID controller, whose output generates both the bias field and the corrective feedback field through the $z$-axis field coil.

\begin{table*}[!t]
\caption{Summary of the feedback loops and associated signal-conditioning parameters. The quoted bandwidths refer to the 3-dB point of the error signals.}
\label{tab:feedback}
\begin{ruledtabular}
\begin{tabular}{ccccccc}
Feedback Loop & Error-Signal Generation & $P$ & $I$ (1/s) & $D$ (ms) & Actuator & Bandwidth \\
\hline
Larmor & $f_0 \pm 20$ kHz, 10 $\mathrm{nT_{rms}}$ excitations & $\sim$20 & 2300 & 0.06 & $z$-coil & 160 Hz \\
$y$ & 150 Hz, $4^\circ$ modulation & $\sim$7 & 100 & 9 & $y$-coil & 5 Hz \\
$x$ & Direct optical readout & $\sim$20 & 500 & 2 & $x$-coil & 10 Hz \\
\end{tabular}
\end{ruledtabular}
\end{table*}

The $y$-feedback loop uses a small 150 Hz transverse tipping modulation corresponding to approximately $4^\circ$ of bias-field sweep. Because the modulation also produces a second-harmonic response in the magnetometer signal (Eq.~\eqref{y-modulation}), the modulation frequency was chosen so that this second harmonic lies outside the Larmor error-signal bandwidth, while the fundamental remains clear of line-frequency harmonics. Demodulation of the first-harmonic response provides a direct measure of the $y$-axis misalignment, as discussed in Section~\ref{sec:y_error}. Separate coils are used for the modulation and corrective fields to further improve loop stability. The $x$-feedback loop is implemented directly from the DC output of the balanced polarimeter, as discussed in Section~\ref{sec:x_error}, and a low-pass filter is used before the PID controller.

\begin{figure}
    \centering
    \includegraphics[width=0.95\linewidth]{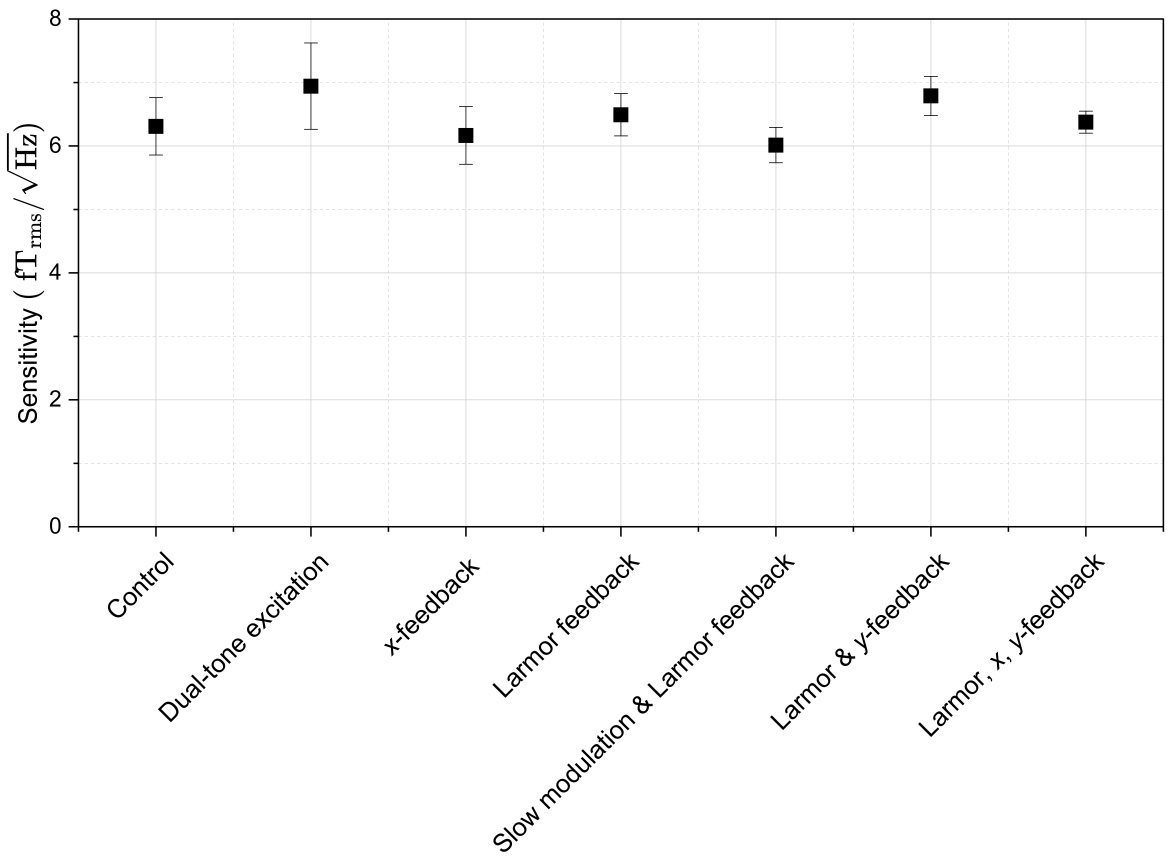}
    \caption{Magnetometer sensitivity under different signal-conditioning and feedback configurations. The measured sensitivity remains near 6.3 $\mathrm{fT_{rms}/\sqrt{Hz}}$ for all feedback combinations, including dual-tone excitation, slow modulation along $y$, Larmor and transverse feedback, and simultaneous operation of all feedback loops.}
    \label{fig:sensitivity}
\end{figure}

The three feedback loops operate in separate spatial directions and frequency bands, allowing simultaneous correction of longitudinal frequency errors and transverse bias-field misalignment. All feedback signals are derived directly from the atomic response without degrading the primary resonant signal. As shown in Fig.~\ref{fig:sensitivity}, the additional signal conditioning required for three-dimensional field stabilization does not measurably degrade sensor performance, and the magnetometer maintains its baseline sensitivity under all investigated feedback configurations.

\begin{figure*}[!t]
    \centering
    \begin{minipage}{0.35\linewidth}
        \centering
        \includegraphics[width=\linewidth]{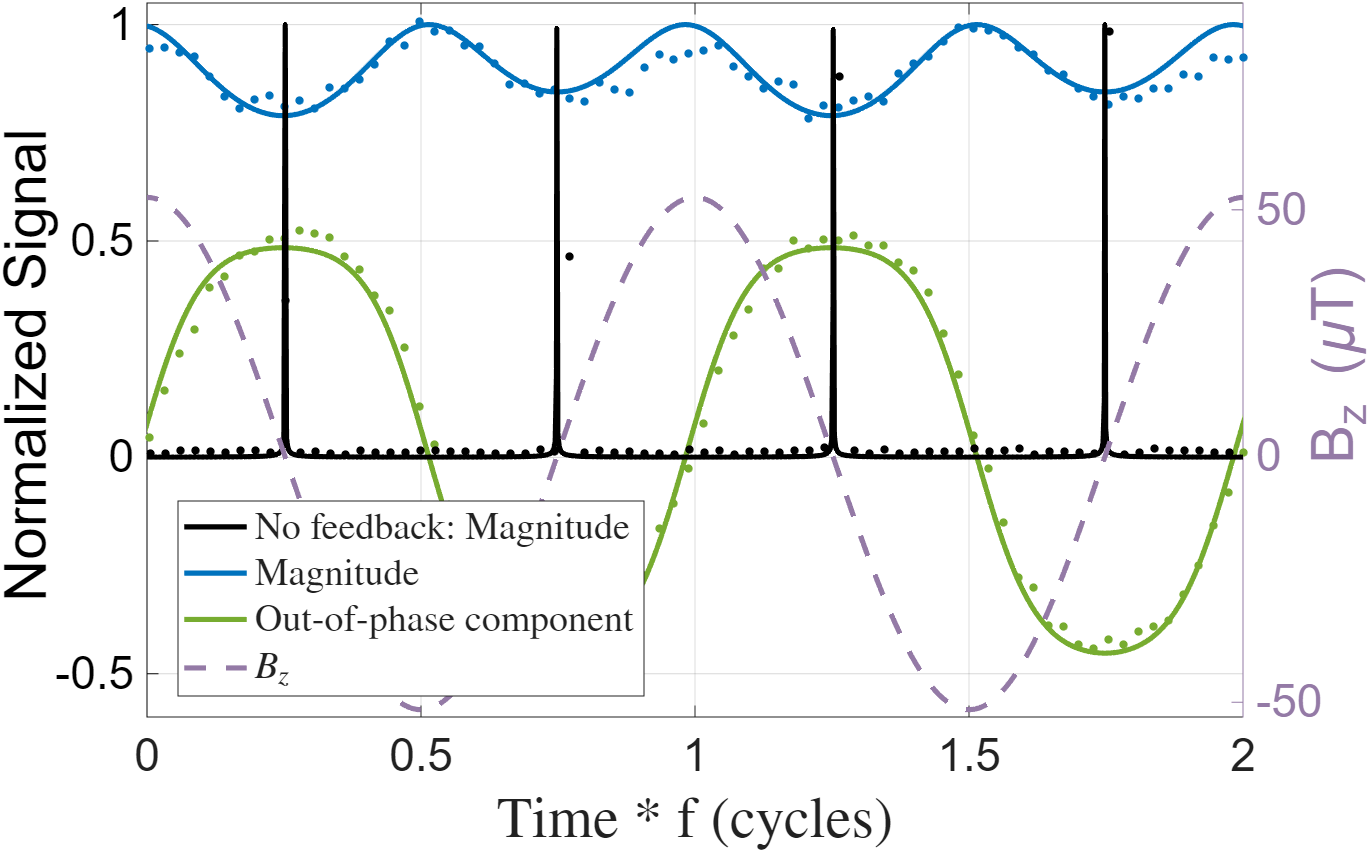}\\
        (a)
    \end{minipage}
    \hspace{0.04\textwidth}
    \begin{minipage}{0.35\linewidth}
        \centering
        \includegraphics[width=\linewidth]{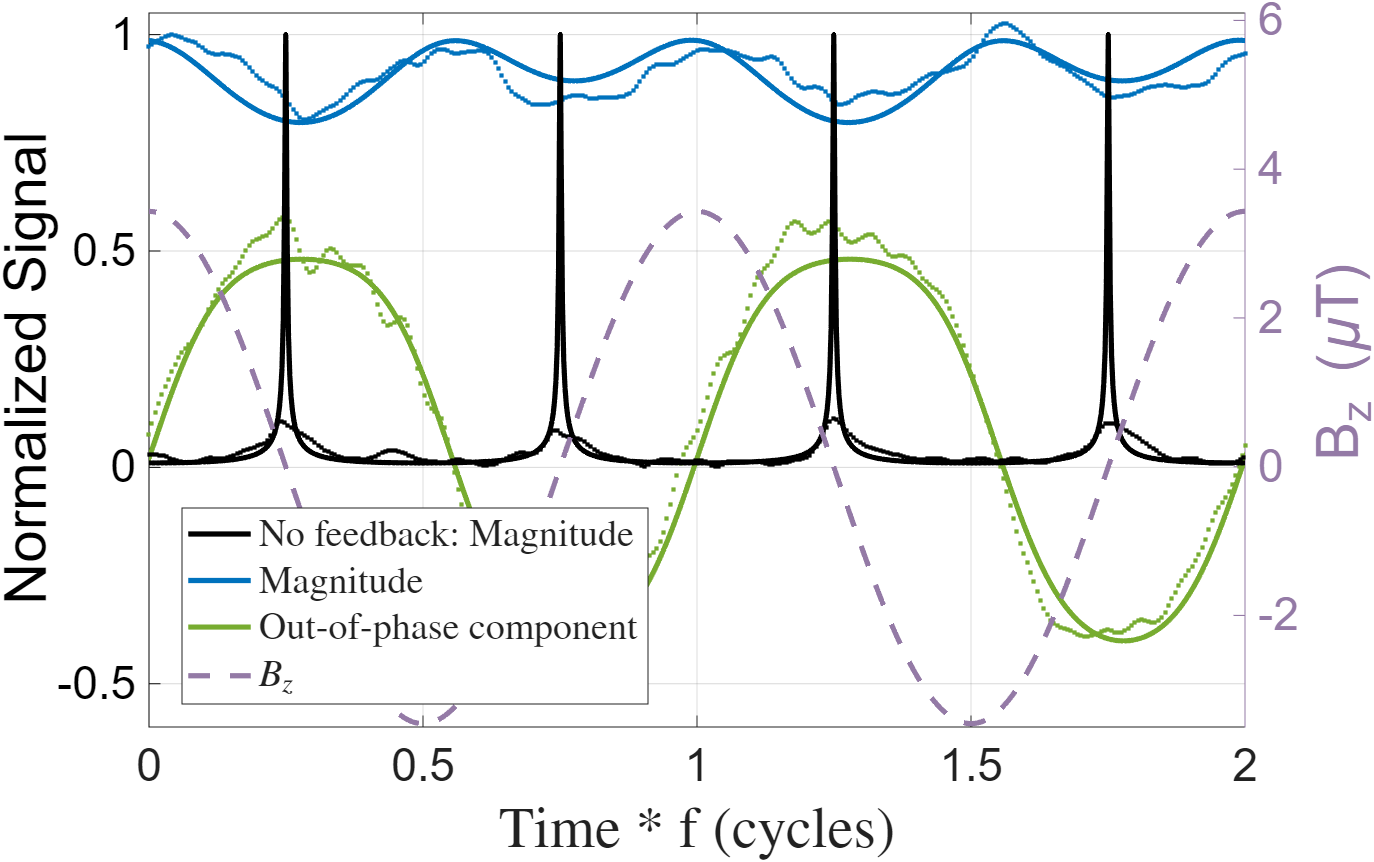}\\
        (b)
    \end{minipage}
    \caption{Normalized magnitude (blue) and out-of-phase (green) magnetometer responses to longitudinal perturbations at (a) 3.5 Hz, 50 $\mu$T and (b) 60 Hz, 3.5 $\mu$T. Points show experimental data and solid curves model fits with the atomic linewidth and small longitudinal offsets as the only free parameters. Black traces show the response without feedback. Because both perturbations create Larmor shifts that exceed the atomic linewidth, the signal is strongly suppressed except near resonance crossings. Under integrator-dominated feedback, the signal is a quarter of a cycle out of phase with $B_z$.}
    \label{z_sweeps}
\end{figure*}

\section{Results}

To evaluate the three-dimensional feedback architecture, the magnetometer was subjected to controlled longitudinal, transverse, and multi-axis bias-field perturbations representative of environmental magnetic disturbances and mechanical motion. Measurements were compared with predictions from the model developed in Section~\ref{ch:theory}. The experiments progress from single-axis perturbations, used to characterize the individual feedback loops, to simultaneous multi-axis perturbations that emulate in-field operating conditions.

\subsection{Larmor feedback and longitudinal perturbations}

\begin{figure*}[!t]
    \centering
    \begin{minipage}{0.3\linewidth}
        \centering
        \includegraphics[width=\linewidth]{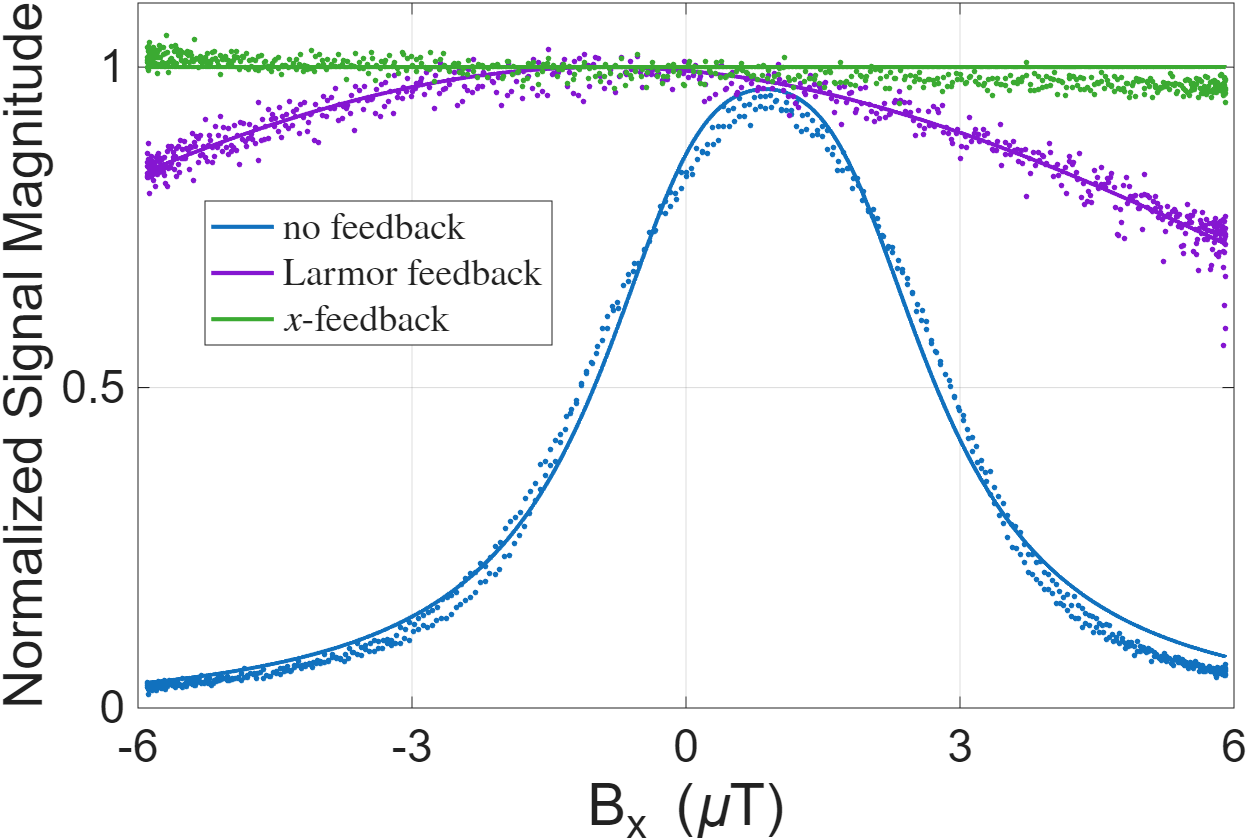}\\
        (a)
    \end{minipage}
    \hspace{0.06\textwidth}
    \begin{minipage}{0.3\linewidth}
        \centering
        \includegraphics[width=\linewidth]{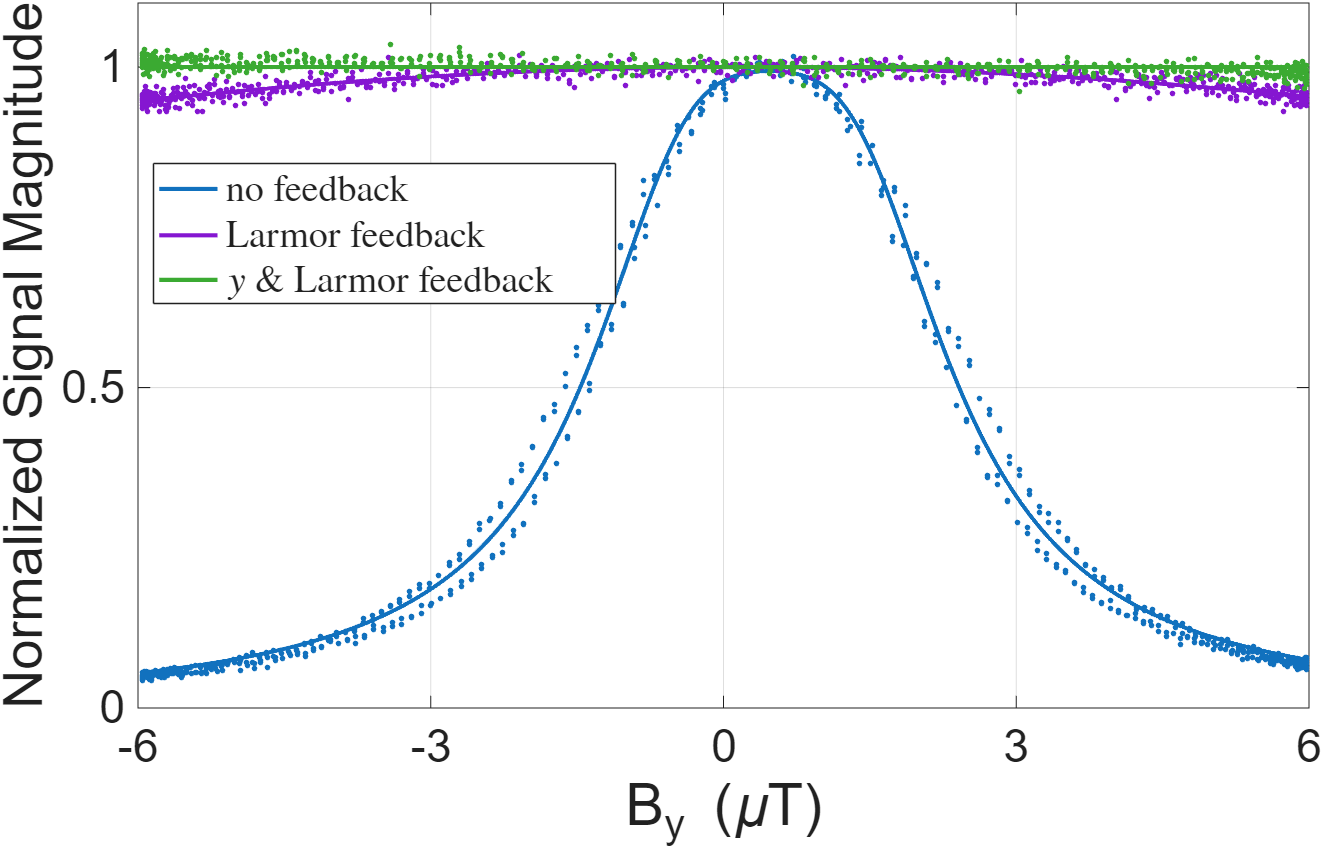}\\
        (b)
    \end{minipage}
    \caption{Magnitude response to transverse perturbations along the $x$ (a) and $y$ (b) axes under different feedback configurations. Points show experimental data and solid curves show model fits. The narrow no-feedback resonance evolves into a broader response when Larmor feedback is enabled and becomes nearly flat when the corresponding transverse feedback loop is enabled. Under Larmor feedback, the response is dominated by bias-field misalignment with substantially stronger angular dependence than predicted by spin-polarization projection.}
    \label{fig:transverse}
\end{figure*}

Longitudinal magnetic-field perturbations are the most detrimental because they directly shift the Larmor frequency. Figure~\ref{z_sweeps}(a) shows the magnetometer response to a low-frequency, large-amplitude perturbation (3.5 Hz, 50~$\mu$T), representative of mechanical motion of nearby magnetic or conductive objects. Without feedback, the perturbation produces a Larmor-frequency excursion of approximately $\pm$350 kHz about $f_0$, corresponding to an excursion of nearly 700 atomic linewidths. Consequently, the signal is strongly suppressed except near resonance crossings, which appear as brief features limited by the experimental dwell time. With feedback providing an integrator-dominated suppression factor exceeding 2,000, the signal magnitude remains above 80\% of its maximum value throughout the perturbation cycle.

Figure~\ref{z_sweeps}(b) shows the corresponding response to a 60 Hz, 3.5 $\mu$T perturbation representative of power-line magnetic interference. Although environmental disturbances at this frequency are typically only a few hundred nanotesla in amplitude \cite{Woltgens2000RSI}, even a 100 nT longitudinal fluctuation produces a Larmor shift larger than the linewidth. Without feedback, the sensor is again driven far from resonance for most of the perturbation cycle. With feedback, a suppression factor of approximately 130 is sufficient to maintain the signal above 80\% of its maximum value.

Remarkably, the closed-loop responses in Figs.~\ref{z_sweeps}(a) and \ref{z_sweeps}(b) are very similar despite the very different perturbation amplitudes and frequencies. This observation is consistent with Eq.~\eqref{generic_scaling}, which predicts that the residual detuning scales with the product of $B_z\,f$. The products are approximately 175 and 210 $\mu$T$\cdot$Hz for the 3.5 Hz and 60 Hz perturbations, respectively, predicting peak Larmor-frequency errors of 0.16 kHz and 0.19 kHz. The same scaling indicates that, for fixed feedback parameters, slower or weaker perturbations produce smaller residual detunings and therefore better signal retention.

The residual detuning can also be estimated from the measured complex signal using Eq.~\eqref{eq:detuning_phase}. The model fits yield effective linewidths of $LW=457\pm3$ Hz and $576\pm3$ Hz for the 3.5 Hz and 60 Hz measurements, respectively, corresponding to coherence times $T_2=1/(\pi LW)$. Using the phase relation $\delta f=-\operatorname{Im}(S)/\operatorname{Re}(S)\,[1/(2\pi T_2)]$, the measured responses yield peak residual frequency errors of 0.17 kHz and 0.22 kHz, respectively.

The two sets of residual frequency errors, one based on prediction and the second on the measured complex phase, show reasonable agreement. The model reproduces the observed amplitudes, phases, and harmonic structure of both datasets, with longitudinal field offsets smaller than 10 nT to account for the observed asymmetries. 

\subsection{Transverse perturbations}
We next examine the compensation of transverse bias-field perturbations. Unlike longitudinal perturbations, transverse perturbations produce smaller Larmor-frequency shifts but alter the orientation of the total bias field relative to the pump, probe and excitation axes. Their dominant effect under Larmor feedback is therefore signal degradation through bias-field tipping rather than resonance detuning. For example, a 60 Hz, 3.5 $\mu$T transverse perturbation produces an equivalent Larmor-frequency shift of less than 2 Hz under the respective feedback loops, well below the atomic linewidth.

Figure~\ref{fig:transverse} shows the response to 8.2 Hz, 6.2 $\mu$T and 5.2 Hz, 6.3 $\mu$T transverse perturbations applied along the $x$ and $y$ directions, respectively. These correspond to approximately 12-degree tipping of the bias field into the probe axis and the second transverse axis. Without feedback, both perturbations produce narrow resonant responses as the total magnetic-field magnitude varies. Engaging Larmor feedback substantially widens these responses by suppressing the frequency detuning, leaving signal variations dominated by field misalignment. When the corresponding transverse feedback loop is additionally enabled, the response becomes nearly flat, demonstrating stabilization of the bias-field direction.

The no-feedback responses are described by the model using fitted effective linewidths of $600 \pm 5$ Hz and $561 \pm 6$ Hz for the $x$- and $y$-perturbations, with small transverse ($<1$ $\mu$T) and longitudinal ($<20$ nT) offsets accounting for asymmetries. With Larmor feedback engaged, the longitudinal offsets are compensated, and the remaining signal variation is modeled empirically as $\cos^m\theta$, where $\theta$ is the bias-field misalignment angle. This form was used because the observed signal decreases more rapidly than predicted by the geometric model of Eq.~\eqref{g_reduced}. The fitted exponents are $m = 12.2 \pm 0.1$ and $m = 2.5 \pm0.1$ for the $x$- and $y$-perturbations, respectively, with transverse offsets below 1 $\mu$T included in the fits.

The fitted exponents substantially exceed the geometric predictions of $m=3$ and $m=1$ from Eq.~\eqref{g_reduced}, indicating a stronger angular dependence than can be explained by geometric projection alone. The discrepancy is particularly pronounced for perturbations along the probe axis and suggests additional effects, potentially involving residual pumping by the probe beam as it traverses the atomic cell 35 times.

\subsection{Large multi-axis perturbations}

We next investigate simultaneous perturbations along multiple axes, which more closely resemble environmental magnetic disturbances and sensor motion. Field variations are on the order of 50 $\mu$T, but due to uni-directional current supplies, not always around zero. The longitudinal perturbations are 2.1 Hz, 50 $\mu$T and the transverse perturbations are 4.2 Hz, 25 $\mu$T in the $xz$ and $yz$ experiments and 21 $\mu$T in the $xy$ experiment. In the experiments with a longitudinal perturbation, the Larmor feedback suppresses them by factors of nearly 4,000, retaining the signal within $\sim$90\%, and leaving a residual field of $\sim$10 nT, visible in the out-of-phase component. The $\sim$0.5 kHz effective linewidth extracted from these measurements is used in the multi-axis models, with longitudinal offsets below 10 nT to reproduce signal asymmetry as the only free parameter.

\begin{figure}[!htbp]
    \centering
    \includegraphics[width=.6\linewidth]{yz_fields.png}\\
    (a)\\[0.2cm]
    \includegraphics[width=0.8\linewidth]{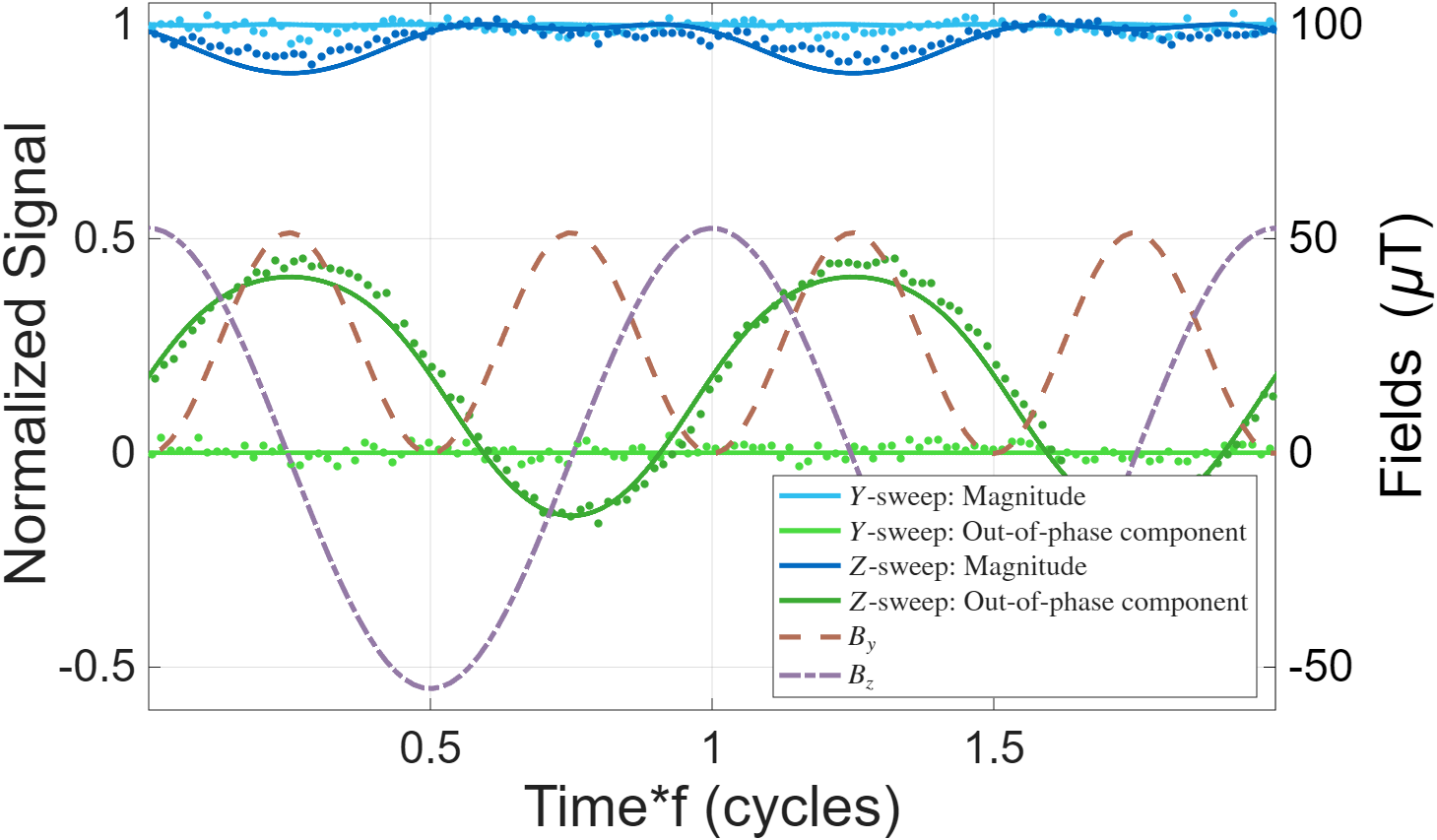}\\
    (b)\\[0.2cm]
    \includegraphics[width=0.8\linewidth]{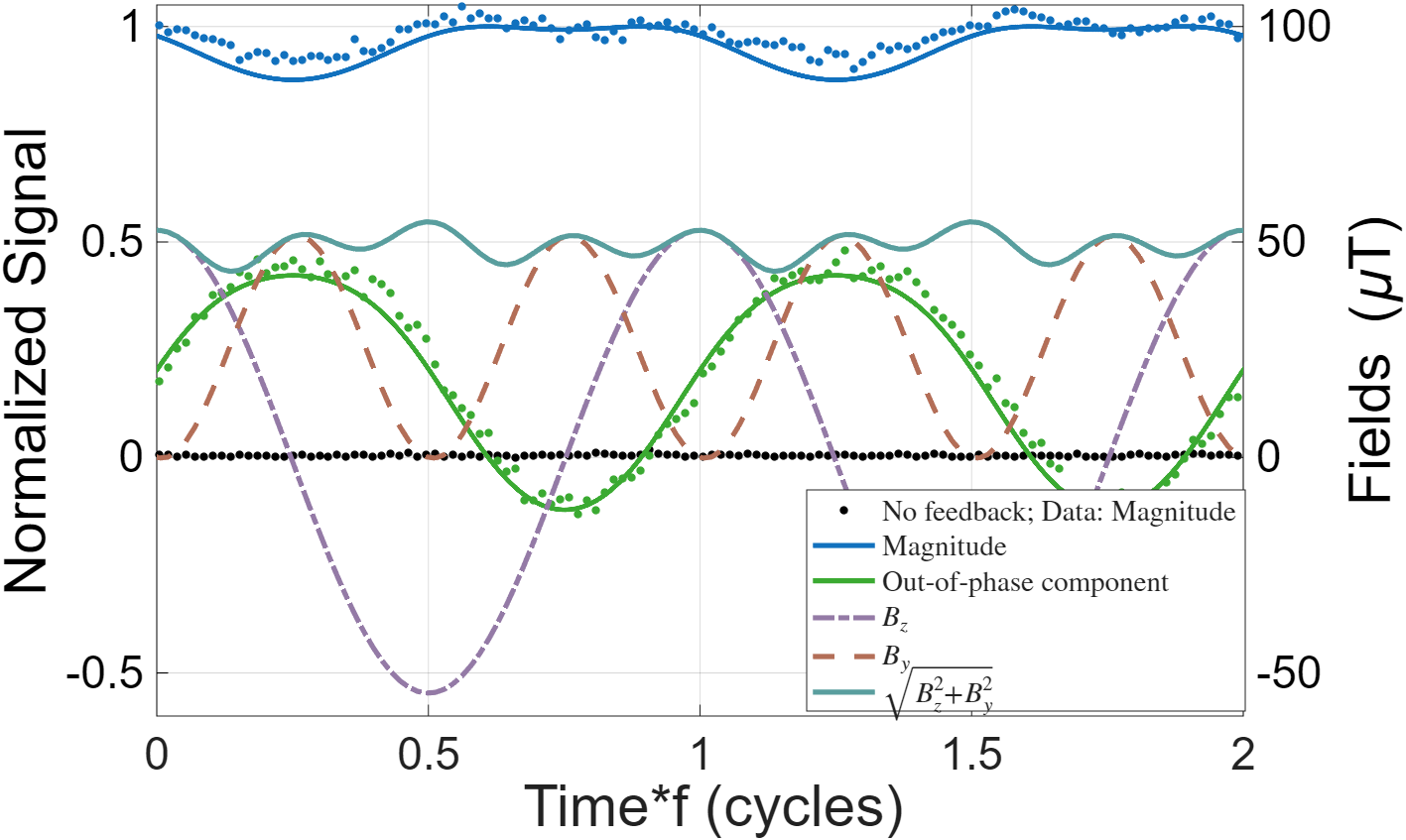}\\
    (c)
    \caption{Magnetometer response to simultaneous perturbations in the $yz$ plane. (a) Applied perturbations in the $yz$ plane. (b) Separate responses (points) with corresponding models (solid lines) to $y$- and $z$-axis perturbations. The transverse field is sufficiently suppressed to maintain a nearly flat response, while the residual longitudinal field introduces variation in the magnitude (blue) and out-of-phase (green) response. (c) Response during combined $yz$ rotation. Without active feedback, the response is null throughout the cycle of perturbation (black).}
    \label{fig:yz}
\end{figure}

\begin{figure*}[!t]
    \centering
    \begin{minipage}[c]{0.32\textwidth}
        \centering
        \includegraphics[width=\linewidth,height=4cm,keepaspectratio]{xz_fields.png}\\
        (a)\\[0.5cm]
        \includegraphics[width=\linewidth,height=7cm,keepaspectratio]{xz_FID.png}\\
        (b)
    \end{minipage}
    \hspace{0.005\textwidth}
    \begin{minipage}[c]{0.60\textwidth}
        \centering
        \includegraphics[width=.9\linewidth,height=4cm,keepaspectratio]{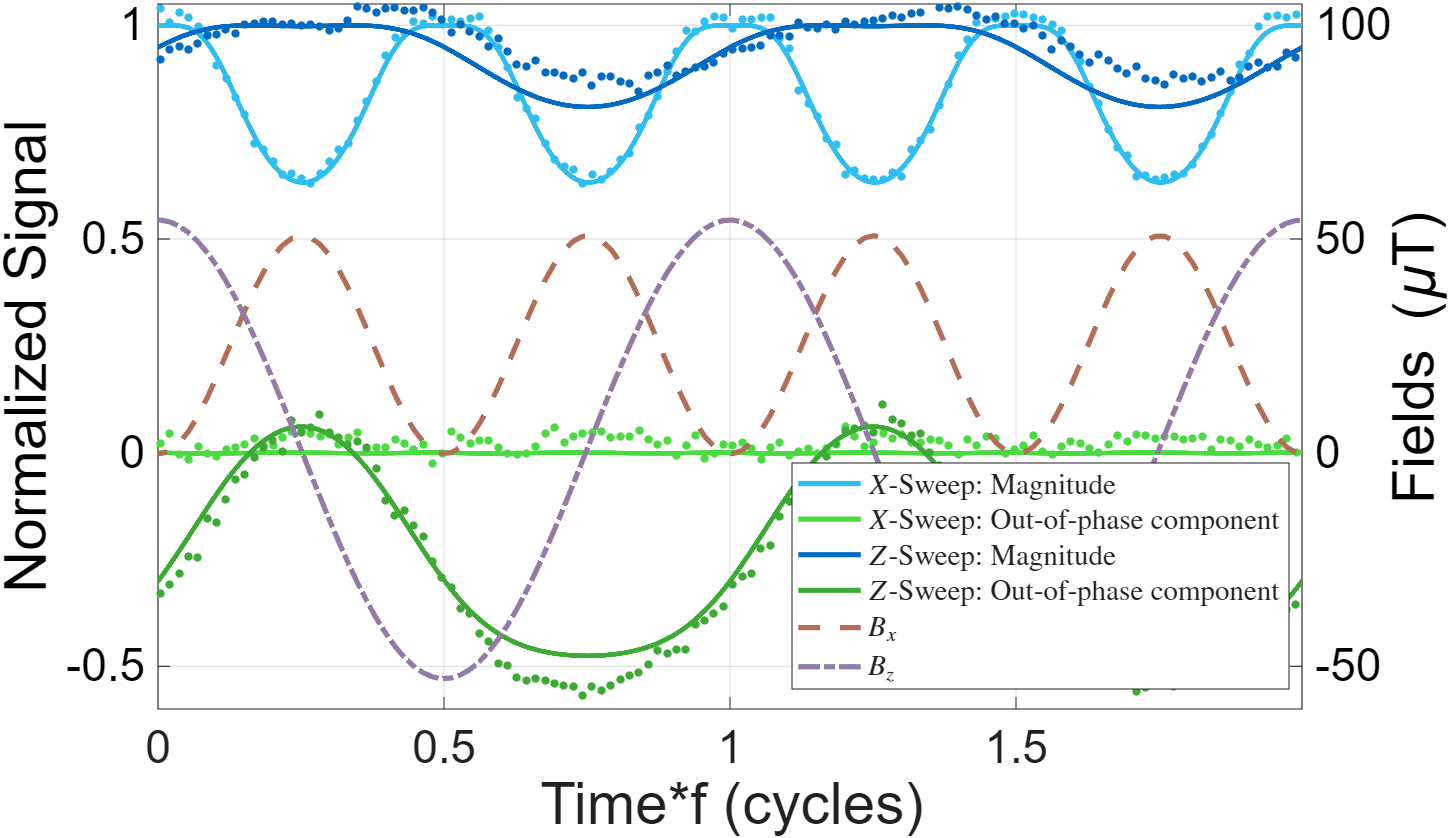}\\
        (c)\\[0.1cm]
        \includegraphics[width=.9\linewidth,height=4cm,keepaspectratio]{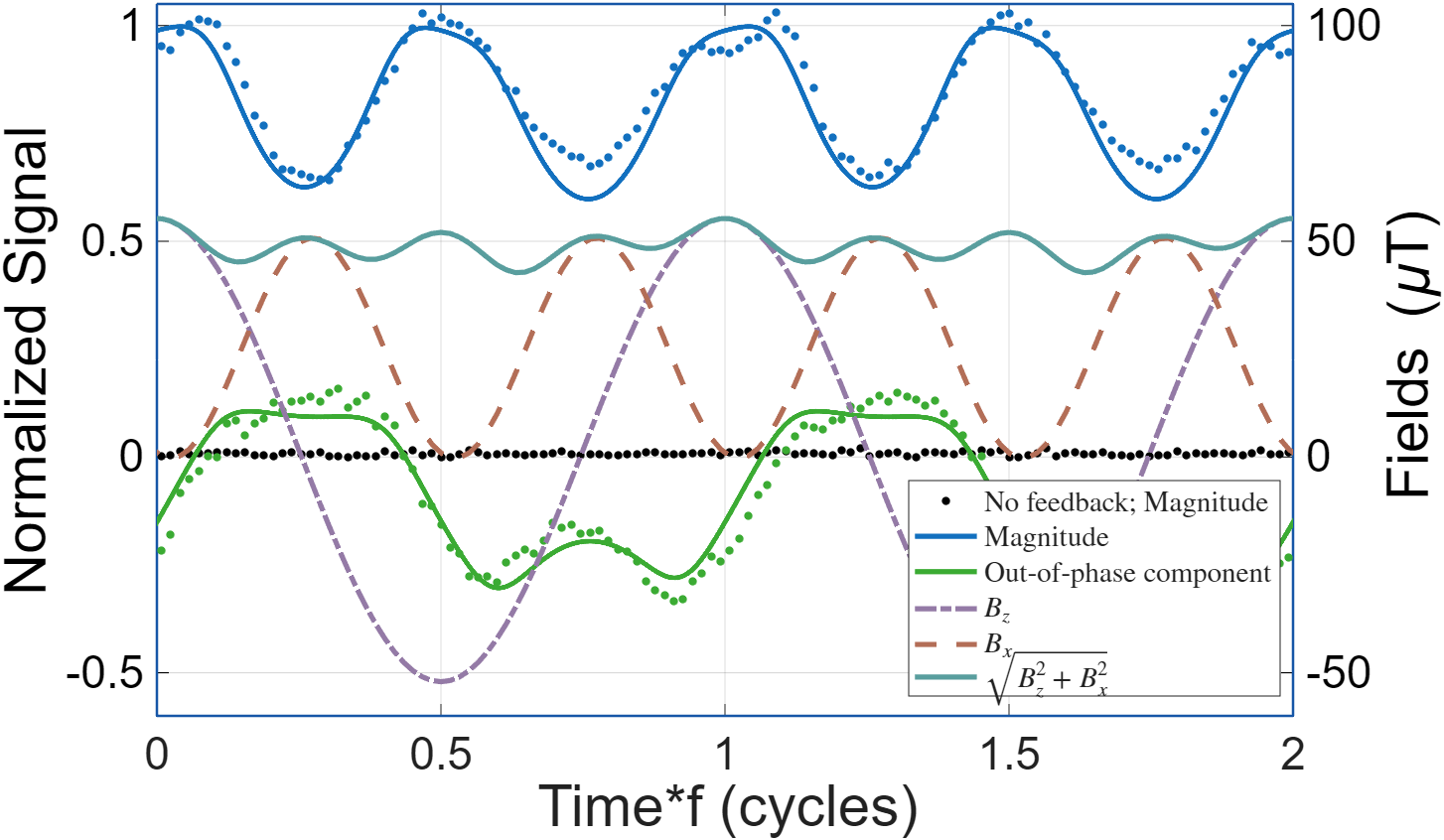}\\
        (d)
    \end{minipage}
    \caption{Magnetometer response to simultaneous perturbations in the $xz$ plane. (a) Applied perturbations in the $xz$ plane. (b) FID spectra recorded with and without an applied $B_x=50~\mu$T, illustrating the linewidth broadening. (c) Separate responses (points) with corresponding models (solid lines) to $x$- and $z$-axis perturbations, showing the normalized magnitude (blue) and out-of-phase components (green). As supported by the timing between field and corresponding response, signal reduction is due to incomplete suppression under longitudinal disturbance, and linewidth broadening caused by coil inhomogeneity under $x$-disturbance. (d) Response during combined $xz$ rotation. Without active feedback, the response is null throughout the cycle of perturbation (black).}
    \label{fig:xz}
\end{figure*}

\begin{figure}[!htbp]
    \centering
    \includegraphics[width=0.4\linewidth]{xy_fields.png}\\
    (a)\\[0.2cm]
    \includegraphics[width=0.7\linewidth]{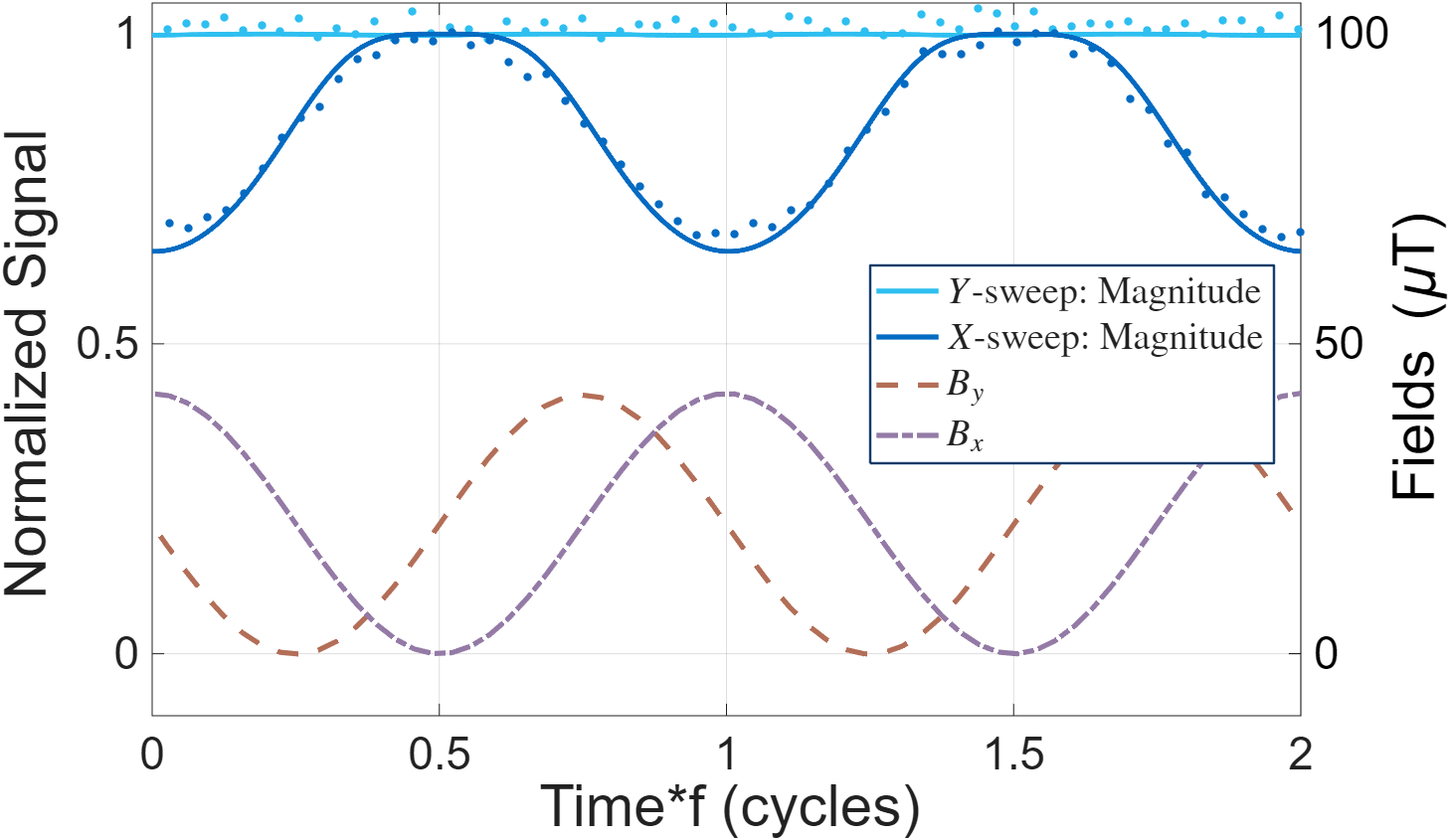}\\
    (b)\\[0.2cm]
    \includegraphics[width=0.7\linewidth]{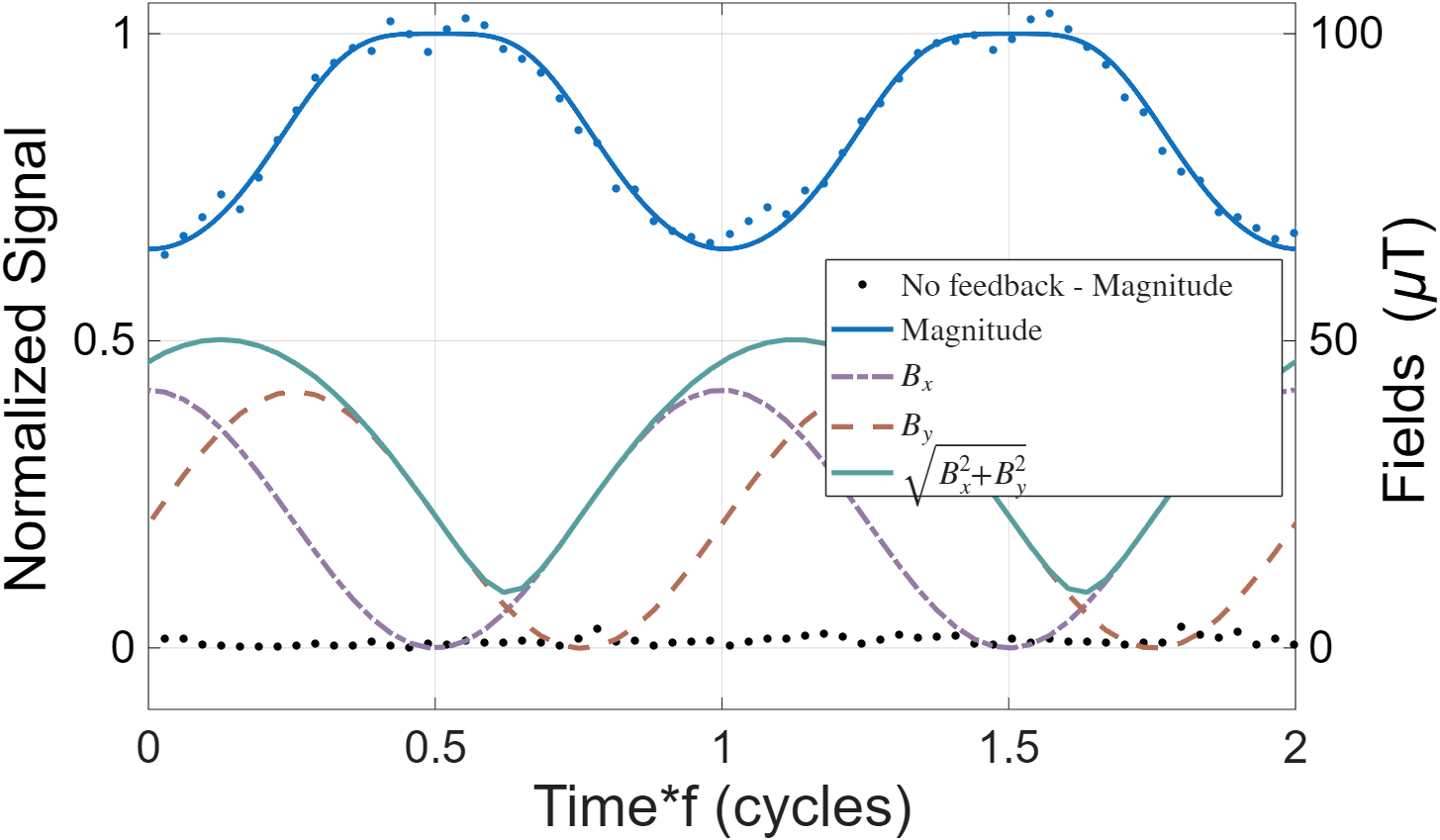}\\
    (c)
    \caption{Magnetometer response to simultaneous perturbations in the transverse ($xy$) plane. (a) Applied perturbations in the $xy$ plane. (b) Separate magnitude responses (points) with corresponding models (solid lines) to individual perturbations. Both perturbations are effectively suppressed by the respective feedback loops, although significant signal is lost due to linewidth broadening caused by the $x$-feedback coil. Still, the Larmor frequency is well matched to the target, creating a null out-of-phase component, omitted here. (c) Response with model during combined $xy$ rotation. Without active feedback, the response is null throughout the cycle of perturbation (black).}
    \label{fig:xy}
\end{figure}

Figure~\ref{fig:yz} shows the response to simultaneous perturbations in the $yz$ plane. Because the magnetometer is intrinsically less sensitive to misalignment along $y$, a transverse-feedback suppression of $\sim$30 is sufficient to maintain a nearly constant response, with the dominant signal variation originating from incomplete suppression of the longitudinal disturbance. The model reproduces the first-harmonic response and asymmetry in the signal magnitude.

Figure~\ref{fig:xz} shows the response to simultaneous perturbations in the $xz$ plane. Unexpectedly, in experiments where $x$-fields are present, a drop in signal is observed at the peak of the field. To test whether this loss comes from field inhomogeneity across the sensing atoms, we recorded Free Induction Decay (FID) spectra with and without a static 50~$\mu$T $x$-field [Fig.~\ref{fig:xz}(b)], the field being canceled by an equal and opposite feedback field. The linewidth broadens from 0.4 to 0.8 kHz. We attribute this to the gradient of $B_z$ produced by the saddle-like transverse coils, which is largest along the direction of the produced field. The sensing atoms are only a few millimeters along $y$, but 10 millimeters along $x$, so the effect is more pronounced for the $x$ coil. Otherwise, the $x$-feedback suppresses the corresponding perturbation by a factor of $\sim$400 sufficiently to maintain the resonant condition, as indicated by the null out-of-phase component in Fig.~\ref{fig:xz}(c). The $x$-perturbation measurement yields an inhomogeneous broadening coefficient of 12 Hz/$\mu$T, with the remaining signal variation due to residual Larmor-frequency error and at a quarter of a cycle out-of-phase with the longitudinal perturbation.

Finally, Fig.~\ref{fig:xy} shows the response to simultaneous transverse perturbations. Both feedback loops sufficiently suppress their respective field components to maintain the Larmor frequency near its target value, and the out-of-phase signal is negligible. The remaining signal variation is dominated by the fitted 14 Hz/$\mu$T broadening, so the signal minimum again coincides with the $B_x$ peak.

Across all three configurations, the model reproduces the principal features of the measured responses despite treating the feedback loops independently. Simultaneous stabilization maintains the magnetometer near its target resonance under substantial multidimensional disturbances with the remaining signal variation arising primarily from incomplete longitudinal suppression and, for perturbations involving $x$, linewidth broadening caused by coil inhomogeneity.

\raggedbottom
\section{Conclusion}

We have demonstrated three-dimensional bias-field stabilization of an RF atomic magnetometer using an entirely atom-based feedback architecture, in which the atomic response provides the error signals for all three axes. For low-frequency disturbances that dominate environmental noise, the closed-loop suppression is set by the integral gain. In this regime, the signal is maintained within the resonance response bandwidth provided that $B_z\,f \lesssim PI/(2\pi\gamma T_2)$ for longitudinal perturbations. For transverse perturbations, bias-field misalignment remains small provided that $(B_\perp/B_0)\,f \ll PI/(2\pi)$. Thus, the product of perturbation amplitude and frequency provides a practical metric for the operating range of the feedback for a given coherence time and controller gain. For our Larmor-loop gain, $PI=5\times10^4~\mathrm{s^{-1}}$, the longitudinal limit is $B_z f \lesssim 300~\mu$T$\cdot$Hz, which covers Earth-scale fields varying within a fraction of a second as well as typical laboratory mains interference.

Unexpectedly, even with the Larmor frequency held on target, misalignment of the bias field degraded the signal more than a simple geometric model predicts. Nevertheless, the transverse feedback compensated for this loss, only limited by inhomogeneity in the feedback coil. For our experimental configuration, the transverse limit is $(B_\perp/B_0)\,f \lesssim 100$ Hz, which is not restrictive for practical applications.

The demonstrated stabilization architecture provides a route toward operating atomic magnetometers in realistic environments with substantial magnetic-field disturbances, reducing the need for magnetic shielding. Because directional information about the bias field is encoded directly in the atomic response, the same signals may also be useful for vector-field measurement.

\vspace{0.5cm}

\begin{acknowledgments}

Support for this project comes from the Office of the Undersecretary of Defense, Director of Defense Research and Engineering for Modernization (DDRE(M)) Quantum Science Office Contract 47QFLA23C0002, and the Defense Advanced Research Projects Agency (DARPA) under Contract No. HR001124C0437.

\end{acknowledgments}

\bibliography{bib}

\end{document}